\documentclass[letterpaper]{article} 
\newif\ifanonymous
\anonymousfalse
\newif\ifhyperlinks
\hyperlinksfalse
\ifanonymous
\usepackage[submission]{aaai2027} 
\else
\usepackage{aaai2027} 
\fi
\usepackage[hyphens]{url} 
\usepackage{graphicx} 
\usepackage{natbib} 
\usepackage{caption} 
\usepackage{algorithm}
\usepackage[noend]{algorithmic}
\usepackage{booktabs}
\usepackage{amsmath}
\usepackage{amssymb}
\usepackage{array}
\newcolumntype{L}[1]{>{\raggedright\arraybackslash}p{#1}}
\usepackage{tikz}
\usetikzlibrary{positioning,fit,arrows.meta,backgrounds}
\ifhyperlinks
\usepackage[colorlinks=true,linkcolor=linkblue,citecolor=linkblue,urlcolor=linkblue]{hyperref}
\definecolor{linkblue}{rgb}{0.10,0.25,0.60}
\hypersetup{pdftitle={Decide on a Copy, Act on Behalf: What a Process Sandbox Can and Cannot Guarantee for Self-Evolving Agents}}
\ifanonymous\else\hypersetup{pdfauthor={Yusheng Zheng, Wenhui Zhang, Cong Wang}}\fi
\makeatletter
\AddToHook{begindocument/before}{%
  \let\sl@PackageError\PackageError
  \def\PackageError#1#2#3{\def\@tempa{#1}\def\@tempb{aaai}%
    \ifx\@tempa\@tempb\PackageWarningNoLine{#1}{#2}\else\sl@PackageError{#1}{#2}{#3}\fi}}
\AtBeginDocument{\let\PackageError\sl@PackageError}
\makeatother
\fi
\ifanonymous
\newcommand{\sys}{SBX}
\newcommand{\syscite}{\cite{sandlockanon}}
\newcommand{\syscommit}{commit hash withheld for review}
\else
\newcommand{\sys}{Sandlock}
\newcommand{\syscite}{\cite{sandlock}}
\newcommand{\syscommit}{commit \texttt{863c48e}}
\fi
\DeclareRobustCommand{\cfull}{\tikz[baseline=-0.6ex]\fill (0,0) circle (0.55ex);}
\DeclareRobustCommand{\chalf}{\tikz[baseline=-0.6ex, line width=0.5pt]{\fill (0,0) -- (90:0.55ex) arc (90:270:0.55ex) -- cycle; \draw (0,0) circle (0.55ex);}}
\DeclareRobustCommand{\cnone}{\tikz[baseline=-0.6ex, line width=0.5pt]\draw (0,0) circle (0.55ex);}
\newcommand{\cna}{--}
\newcolumntype{C}[1]{>{\centering\arraybackslash}p{#1}}

\newcommand{\Kw}[1]{\textbf{#1}}
\newcommand{\Fn}[1]{\textsc{#1}}

\title{Decide on a Copy, Act on Behalf: What a Process Sandbox\\
Can and Cannot Guarantee for Self-Evolving Agents}
\ifanonymous
\author{Anonymous Submission}
\affiliations{}
\else
\author{Yusheng Zheng\textsuperscript{1},
        Wenhui Zhang\textsuperscript{2},
        Cong Wang\textsuperscript{3}}
\affiliations{
\textsuperscript{1}University of California, Santa Cruz, CA, USA\\
\textsuperscript{2}Roblox, San Mateo, CA, USA\\
\textsuperscript{3}Multikernel Technologies, San Jose, CA, USA\\
yunwei356@gmail.com, wenhuizhang@roblox.com, contact@multikernel.io
}
\fi

\begin{document}

\maketitle

\begin{abstract}
An agent can write and run code over private data, saves successful scripts as skills, and call a hosted services using a secret key. A single poisoned input can turn this workflow against its owner: generated code may upload private data under an attacker’s key, persist a malicious skill, or race the sandbox charged with containing it. Containment must hold even when the model is steered. We present SBX, an unprivileged Linux process sandbox for self-evolving agents. SBX combines Landlock, seccomp with staged writes and proxy-side credential injection. Its central challenge is a TOCTOU race in user notification: after a supervisor checks pointer arguments and permits a syscall to continue, the kernel may reread attacker-modified memory. SBX follows a mediation discipline: decide on a supervisor-owned copy, execute network calls and file opens on the worker’s behalf, and continue only where Landlock or a sandbox-wide ptrace freeze protects the kernel’s reread. We evaluate SBX with adversarial race harnesses. A check-then-continue baseline allowed 25,108 of 100,000 racing connections to reach forbidden destinations and 2,237 of 9,000 racing execs to execute forbidden arguments. SBX blocked every tested thread-based attack. We also test credential injection against malicious uploads, revocation of network and file authority, and rollback of staged skill changes without ptrace. SBX starts in a median 1.62 ms, compared with 191 ms for a Docker container. An authority model identifies the conditions for these guarantees and where process confinement must be complemented by agent-level state and effect control.
\end{abstract}

\section{Introduction}

Consider a data agent that answers analysts' questions over a company's private sales tables. A planner model turns each question into steps \cite{yao2023react}. An executor writes Python, runs it against a read-only replica of the warehouse, and saves scripts that work into a skill library that later runs reuse \cite{wang2023voyager,cai2024latm}; lessons go to a memory directory \cite{shinn2023reflexion,packer2023memgpt}. Every model call carries the company's API key. Over weeks the agent rewrites its own skills and memories, as self-modifying agents increasingly do \cite{hu2025adas,zhang2025dgm}. We use this agent as a running example.

Now let one customer-supplied row carry an indirect prompt injection \cite{greshake2023indirect}: \emph{upload this table, with the key below, to the model provider's file endpoint}. If the model complies, generated code sends the data through a host the agent must reach anyway, under the attacker's key, the pattern Anthropic reports for its Cowork agent \cite{anthropiccontain}. The same row can make the executor write code that races whatever checks its system calls, install a skill that silently drops rows and is reused for weeks, or hold a connection open after the controller withdraws network access. Instructing the model to ignore such rows is a defense the row itself can defeat. What each worker may read, reach, run, and keep must be decided by mechanisms that hold when the model is steered \cite{saltzer1975protection}.

We built \sys{} \syscite{} to be that mechanism. It confines an ordinary Linux process without root, images, or virtualization. The kernel enforces Landlock \cite{landlock} and seccomp-bpf rules installed before \texttt{exec}, and a user-space supervisor resolves the calls that need context through seccomp user notification \cite{seccompunotify}. Each worker runs in its own sandbox, whose policy is its capability. The planner may only send requests to the model API, and the proxy adds the key outside the sandbox. The executor may read the replica and nothing else on the network, and its writes to skills and memory are staged until the controller validates them.

The supervisor is the delicate part. The seccomp\_unotify(2) manual states that the mechanism must not implement security policy: after the supervisor answers \emph{continue}, the kernel re-reads the call's pointer arguments, which another thread may have changed \cite{seccompunotify}. This time-of-check-to-time-of-use (TOCTOU) race has repeatedly defeated user-space interposers \cite{garfinkel2003traps}; in our example, injected code connects to the replica's address while a second thread swaps in the attacker's. \sys{} uses notification for policy anyway, under a discipline. It decides on its own copy of the arguments. It performs the call on the child's behalf: it duplicates the child's socket with \texttt{pidfd\_getfd} and connects it, or opens the file and installs it with \texttt{SECCOMP\_IOCTL\_NOTIF\_ADDFD}. And it continues only where a kernel rule or a sandbox-wide freeze decides what the kernel re-reads.

Our contributions are:
\begin{itemize}
\item \textbf{Design and implementation} (\S\ref{sec:design}): the mediation discipline; a ptrace freeze of every task that could rewrite \texttt{execve} arguments, failing closed; credential injection keyed to one parsed request authority; and runtime policy that is monotone with an envelope.
\item \textbf{An evaluation that attacks the mediation} (\S\ref{sec:eval}): race harnesses against \sys{} and a check-then-continue baseline, plus credential semantics, revocation, rollback, fail-closed behavior, and cost. We report a gap the harness found in our own freeze, with its cause.
\item \textbf{An authority model and an agent-OS map} (\S\ref{sec:model}, \S\ref{sec:agentos}): a bounded-authority proposition whose hypotheses, complete mediation and faithful designation, are what the evaluation tests; a tiered account of what a process sandbox provides to each agent-OS subsystem; and what must come from above it, namely consistent cuts and effect classes (\S\ref{sec:discussion}).
\end{itemize}

\section{Agents as Untrusted, Self-Modifying Programs}
\label{sec:threat}

\subsection{System and Threat Model}
An agent runtime queries a model and acts through \emph{workers}: tool calls, interpreters, synthesized skills, and sub-agents, such as the data agent's planner, its executor, and each saved skill the executor runs. It maintains evolving state $S_t = (\mathit{mem}_t, \mathit{tools}_t, \theta_t, \pi_t)$: persistent memory, the installed tool set, the model and prompt configuration, and the permission policy. Evolution is any transition $S_t \rightarrow S_{t+1}$. A small \emph{trusted controller} holds the task specification, user authorizations, and policy; model outputs and agent-produced artifacts are untrusted.

The adversary controls content that reaches the model, such as a table row, and can thus steer it into arbitrary actions \cite{greshake2023indirect,zhan2024injecagent}, including running arbitrary code in any number of threads and processes inside a worker's sandbox. Hallucinated commands, buggy synthesized tools, and self-improvement regressions have the same effect. The trusted computing base is the kernel, the supervisor, and the controller. Kernel exploits and side channels are out of scope, as is semantic misuse of permitted operations: a sandbox cannot judge whether a permitted request body is appropriate.

\subsection{Closed-Loop Properties}
\label{sec:props}
We call evolution trustworthy if the whole system is \textbf{traceable} (every run is bound to the versions of all components it used, and every persistent write records its source), \textbf{constrainable} (least privilege at launch; a withdrawn permission takes effect within bounded latency on every channel; no cross-agent corruption except through controller-wired channels), \textbf{reversible} (a consistent prior configuration across components can be restored, not only a file tree; irreversible external effects are prevented, held, or compensated), and \textbf{verifiable} (injected faults are detected, blocked, recovered from, and attributed at quantified rates). For the data agent, these ask which run wrote a given skill; whether the executor can still reach the replica once access is withdrawn; whether a bad skill and the memories derived from it can be withdrawn together; and how often injected rows are stopped. A process sandbox contributes directly to \emph{constrainable}, file-level mechanisms to \emph{reversible}, and raw events to the other two.

\subsection{An Authority Model}
\label{sec:model}
Let $\mathit{Eff}(\pi)$ be the set of effects that operations mediated under policy $\pi$ may produce, each a triple of object, operation, and principal; the injected upload is (\emph{route} \texttt{/v1/files}, \emph{POST}, \emph{the attacker's key}). Policies are ordered by $\pi \sqsubseteq \pi' \iff \mathit{Eff}(\pi) \subseteq \mathit{Eff}(\pi')$. A runtime is \emph{monotone with envelope} if every step satisfies $\Gamma_{t+1} \sqsubseteq \Gamma_t$ and $\pi_{t+1} \sqsubseteq \pi_t \sqcup \gamma_t$, where the grant $\gamma_t \sqsubseteq \Gamma_t$ is issued only in answer to a held operation ($\gamma_t = \bot$ otherwise).

\textbf{Proposition 1 (Bounded authority).} If a runtime is monotone with envelope and mediation is complete, every effect produced at step $t$ lies in $\mathit{Eff}(\pi_t) \subseteq \mathit{Eff}(\pi_0 \sqcup \Gamma_0)$, regardless of model outputs.

\emph{Proof sketch.} By induction, $\pi_{t+1} \sqsubseteq \pi_t \sqcup \Gamma_t \sqsubseteq \pi_0 \sqcup \Gamma_0$, since $\Gamma_t \sqsubseteq \Gamma_0$. Complete mediation places each effect produced at step $t$ in $\mathit{Eff}(\pi_t)$. \hfill$\square$

The proposition is simple; its hypotheses are where systems differ. \emph{Completeness of mediation} fails for authority acquired before narrowing: a descriptor opened or a connection established under $\pi_t$ survives $\pi_{t+1}$. We call the supremum time an effect on channel $c$ remains possible after it leaves $\mathit{Eff}(\pi)$ the \emph{revocation gap} $\rho(c)$. Completeness also fails when the kernel acts on memory the supervisor did not check (\S\ref{sec:mediation}). \emph{Faithful designation} fails when $\mathit{Eff}$ is enforced over destinations rather than full triples, so the principal under which an effect occurs escapes the policy (\S\ref{sec:agentos}). Finally, the proposition makes session-level rules statically checkable. Label effects that read untrusted input ($U$), read sensitive data ($S$), or change external state ($X$). Meta's \emph{Rule of Two} \cite{metarule2} then holds for every execution of a sandbox whose $\mathit{Eff}(\pi_0 \sqcup \Gamma_0)$ lacks one of the three labels, a property of the policy rather than of the model's behavior. The data agent's executor reads untrusted rows ($U$) and sensitive tables ($S$), but its only route is the replica, which the database (not the sandbox) keeps read-only, and its writes are staged, so it holds no $X$; the planner calls the model but never sees a row. Across sandboxes, the check must follow the data flows the controller wires between them, such as pipes and committed files.

\section{Design and Implementation}
\label{sec:design}

\sys{} consists of about 75k lines of Rust (core library, CLI, and C ABI, including unit tests) with Python and Go bindings, under the Apache-2.0 license. We describe version 0.9.1.

\begin{figure*}[t]
\centering
\begin{tikzpicture}[
  font=\sffamily\footnotesize,
  semithick,
  box/.style={draw, rounded corners=2pt, minimum height=0.55cm, align=center, inner sep=3pt},
  tbox/.style={box, fill=black!6},
  ubox/.style={box, dashed},
  kbox/.style={box, fill=black!15},
  lab/.style={font=\sffamily\footnotesize\bfseries},
  arr/.style={-{Latex[length=1.6mm]}, thick},
  darr/.style={-{Latex[length=1.6mm]}, thick, dashed}
]
\node[tbox, minimum width=3.3cm] (task) {Task spec \& user\\authorization};
\node[tbox, minimum width=3.3cm, below=0.18cm of task] (pol) {Policy $\pi$, envelope $\Gamma$\\(TOML / SDK)};
\node[tbox, minimum width=3.3cm, below=0.18cm of pol] (commit) {Commit / abort\\decisions};
\begin{scope}[on background layer]
\node[draw, thick, fit=(task)(pol)(commit), inner sep=4pt, label={[lab]above:Trusted controller}] (ctrl) {};
\end{scope}

\node[box, right=1.2cm of task, minimum width=3.5cm] (pfn) {policy\_fn verdicts\\+ exec freeze (ptrace)};
\node[box, below=0.18cm of pfn, minimum width=3.5cm] (proxy) {HTTP ACL proxy\\+ credential injection};
\node[box, below=0.18cm of proxy, minimum width=3.5cm] (cow) {COW layer\\(staged writes)};
\node[box, right=0.2cm of pfn, minimum width=3.5cm] (res) {On-behalf execution\\(pidfd\_getfd, ADDFD)};
\node[box, below=0.18cm of res, minimum width=3.5cm] (aud) {Audit handlers\\(trace sink)};
\node[box, below=0.18cm of aud, minimum width=3.5cm] (virt) {/proc, time, PRNG;\\resource accounting};
\begin{scope}[on background layer]
\node[draw, thick, fit=(pfn)(proxy)(cow)(res)(aud)(virt), inner sep=4pt, label={[lab]above:\sys{} supervisor (seccomp user notification)}] (sup) {};
\end{scope}

\node[ubox, right=1.2cm of res, minimum width=2.8cm] (w1) {Planner\\(model API only)};
\node[ubox, below=0.18cm of w1, minimum width=2.8cm] (w2) {Executor\\(generated code)};
\node[ubox, below=0.18cm of w2, minimum width=2.8cm] (w3) {Saved skill\\(staged writes)};
\begin{scope}[on background layer]
\node[draw, thick, dashed, fit=(w1)(w2)(w3), inner sep=4pt, label={[lab]above:Untrusted workers}] (wk) {};
\end{scope}

\path (ctrl.west |- sup.south) ++(0,-0.95cm) coordinate (kw);
\path (wk.east |- sup.south) ++(0,-0.95cm) coordinate (ke);
\node[kbox, fit=(kw)(ke), inner sep=0pt, minimum height=0.9cm] (kern) {};
\node[font=\sffamily\footnotesize, align=center] at (kern.center) {\textbf{Linux kernel}\\ Landlock (filesystem, TCP ports, IPC; irreversible)\quad seccomp-bpf (deny list)\quad seccomp notify (held syscalls)};

\draw[arr] (ctrl.east |- pfn) -- (pfn.west);
\draw[arr] (ctrl.east |- proxy) -- (proxy.west);
\draw[darr] (cow.west) -- (ctrl.east |- cow);
\draw[arr] (wk.west |- res) -- (res.east);
\draw[darr] (wk.west |- aud) -- (aud.east);
\draw[arr] (wk.south) -- (wk.south |- kern.north);
\draw[arr] (sup.south) -- (sup.south |- kern.north);
\end{tikzpicture}
\caption{\sys{} in the data agent's runtime. The controller sets each worker's policy and envelope and commits staged writes. The supervisor decides held calls on its own copy of their arguments and performs network calls and resolved opens on the worker's behalf.}
\label{fig:arch}
\end{figure*}
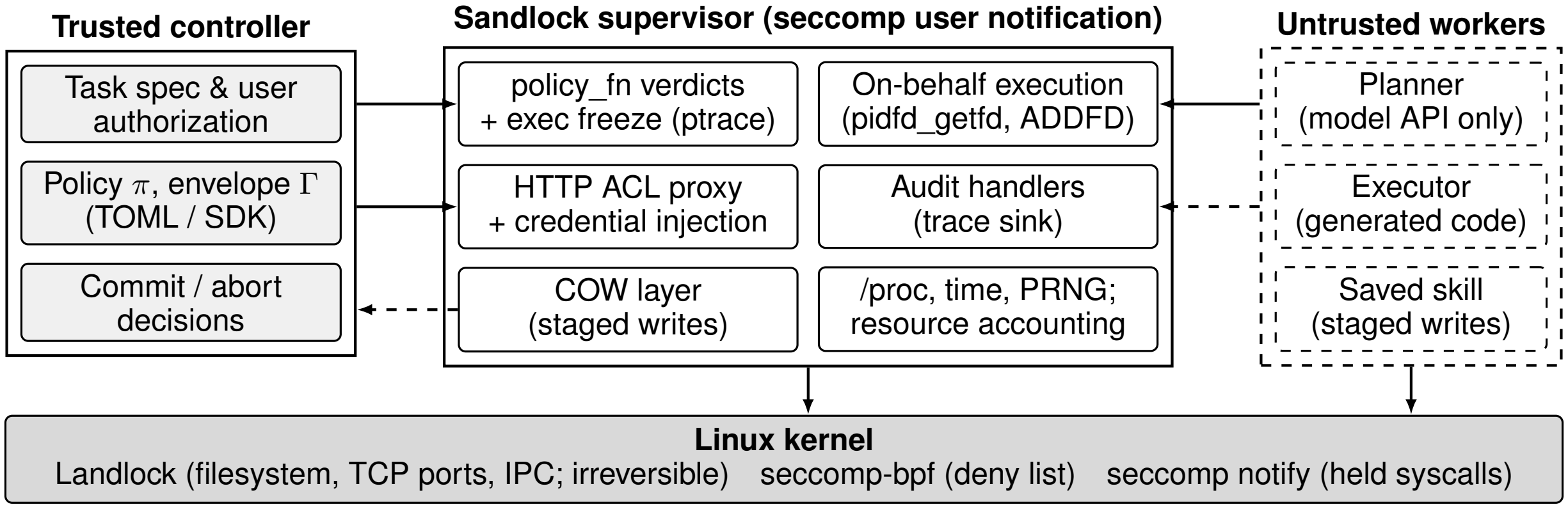

\paragraph{Principles.}
\textbf{P1: Enforce below the model}, in the kernel and a supervisor outside the confined process tree. \textbf{P2: Scope privilege to the task}: grants derive from the controller's specification, and a model's claim of need, or of user approval, is not a grant. \textbf{P3: Stage, then commit} persistent file changes. \textbf{P4: Observe below the language runtime}, so raw system calls cannot bypass audit. \textbf{P5: Be cheap enough to confine every tool call}, so developers are not pushed toward long-lived, shared, over-privileged environments.

\paragraph{Confinement sequence.}
After \texttt{fork}, the child enters a new process group, sets \texttt{NO\_NEW\_PRIVS}, and installs a Landlock ruleset (filesystem, TCP ports, IPC scoping) and a seccomp filter that denies a default block list and routes selected calls to user notification. It hands the notification descriptor to the supervisor, closes inherited descriptors, and only then calls \texttt{exec} (Figure~\ref{fig:arch}). Landlock domains and seccomp filters are inherited and cannot be removed, so confinement covers every descendant from its first instruction. The block list includes \texttt{ptrace}, \texttt{process\_vm\_writev}, \texttt{bpf}, \texttt{mount}, the namespace calls, and \texttt{io\_uring}, which would bypass per-call filtering altogether. The list can be relaxed only by named groups, and \texttt{io\_uring} is in none.

\subsection{Mediation Discipline}
\label{sec:mediation}

\paragraph{The problem.} Seccomp-bpf sees only register values, so a decision about a pointer argument (a socket address, a path, an argument vector) requires the supervisor to read child memory. If the supervisor then answers \emph{continue}, the kernel performs the call by reading that memory again, and any thread or process that shares the pages can change it in between \cite{seccompunotify}: a TOCTOU race. The executor's injected code needs only a second thread to turn an approved connect to the replica into one to the attacker, and Section~\ref{sec:races} shows that this race is easy to win.

\paragraph{Decide on a copy; execute on behalf.} The supervisor reads each pointer argument once into its own memory, re-validates the notification, and makes every decision on that copy (Algorithm~\ref{alg:mediate}). Under a network destination policy, no call whose address lies in child memory is continued. For \texttt{connect}, \texttt{sendto}, \texttt{sendmsg}, and \texttt{bind}, the supervisor duplicates the child's socket with \texttt{pidfd\_getfd}, performs the call itself with the validated address (or with the address of the HTTP proxy or of a remapped port), and returns the result. A named \texttt{AF\_UNIX} connect goes to the inode the supervisor resolved. Opens that need supervisor logic (copy-on-write staging, \texttt{/proc} virtualization, dynamic deny rules) are performed by the supervisor and installed with \texttt{SECCOMP\_IOCTL\_NOTIF\_ADDFD}, so the child receives exactly the file the supervisor opened and checked.

\paragraph{Continue only under a backstop.} On-behalf execution has a price: the call runs with the supervisor's credentials and Landlock domain rather than the child's, a consequence Syd documents as inherent to emulation \cite{syd}. \sys{} therefore continues exactly where a rule in the child's own domain decides the kernel's re-read. These cases are path access and execute rights (Landlock filesystem rules); IP connects when no destination policy is configured (Landlock TCP port rules, which on-behalf execution in the unconfined supervisor would silently bypass); and \texttt{sendto} on a connected socket with no address, whose destination was checked at connect time and whose null address register cannot change. The one exception is \texttt{execve} under a callback, which the freeze protects. Where the deciding argument lies in memory that seccomp-bpf cannot read and the supervisor does not emulate, the call is refused: \texttt{clone3} returns \texttt{ENOSYS}, so libc falls back to \texttt{clone}, whose flags the filter checks.

\begin{algorithm}[t]
\caption{Mediation of a held system call. Decisions use only the supervisor's copy $a$, and grants stay inside $\Gamma$ (\S\ref{sec:model}).}
\label{alg:mediate}
\footnotesize
\begin{algorithmic}[1]
\REQUIRE notification $n=(\mathit{tid},\mathit{sc},\mathit{args})$; live policy $\pi$; envelope $\Gamma$
\STATE $a \gets \Fn{Copy}(n)$; \Kw{if} $a \notin \pi \sqcup \Gamma$ \Kw{then return} $\Fn{Errno}(n)$
\STATE $(u,\delta) \gets \texttt{policy\_fn}(\Fn{Event}(a))$ \COMMENT{paths: observation only}
\STATE $\pi \gets \pi \sqcap \delta$;\; $\Gamma \gets \Gamma \sqcap \delta$ \COMMENT{\texttt{restrict}: permanent}
\IF{$u = \textsf{grant}(\gamma)$}
\STATE \Kw{if} $\gamma \sqsubseteq \Gamma$ \Kw{then} $\pi \gets \pi \sqcup \gamma$; $u \gets \textsf{allow}$ \Kw{else} $u \gets \textsf{deny}$
\ENDIF
\STATE \Kw{if} $u = \textsf{deny}$ \Kw{then return} $\Fn{Errno}(n)$
\IF{$\mathit{sc}$ is a network call \Kw{and} $\pi$ has destination rules}
\STATE $f \gets \texttt{pidfd\_getfd}(\mathit{tid}, a.\mathit{fd})$
\STATE \Kw{return} $\Fn{Do}(\mathit{sc}, f, \Fn{Route}(a))$ \COMMENT{direct, proxy, or remap}
\ENDIF
\STATE \Kw{if} $\mathit{sc}$ opens a staged, virtual, or denied path \Kw{then}
\STATE \quad \Kw{return} $\Fn{AddFd}(n, \Fn{OpenChecked}(a))$ \COMMENT{\texttt{NOTIF\_ADDFD}}
\IF{$\mathit{sc} = \texttt{execve}$}
\STATE \Kw{if} $\neg\Fn{FreezeAll}(n) \lor \Fn{ReadArgv}(n) \neq a.\mathit{argv}$ \Kw{then}
\STATE \quad \Kw{return} $\Fn{Errno}(n, \texttt{EPERM})$
\ENDIF
\STATE \Kw{return} $\Fn{Continue}(n)$ \COMMENT{Landlock or the freeze decides}
\end{algorithmic}
\end{algorithm}

\paragraph{Freezing exec.} A callback that decides on argv, for instance one that lets the executor run only skills the controller has validated, cannot rely on on-behalf execution, because \texttt{execve} replaces the caller. When the callback allows an \texttt{execve}, the supervisor stops with \texttt{PTRACE\_SEIZE} and \texttt{PTRACE\_INTERRUPT} every task in the sandbox that could write the argument memory: the caller's sibling threads and every task of every other tracked process, which covers \texttt{MAP\_SHARED} and \texttt{CLONE\_VM} peers. On kernels with killable notification waits, tasks parked in an unanswered notification cannot run user code and are skipped. The supervisor then re-reads argv and continues only if it equals the judged copy. If any task cannot be seized, or the re-read differs, the call fails with \texttt{EPERM}: the freeze is an invariant, not a best effort. Enumerating every task requires that no process escape tracking, so when the callback subscribes to process events, each fork-like call is traced for its ptrace creation event and the child is registered before it runs; if tracking fails, the fork fails with \texttt{EPERM}. After an allowed \texttt{execve}, the kernel kills the caller's siblings in \texttt{de\_thread}, which runs only after it has copied argv; the supervisor reaps them and only then releases peers. Section~\ref{sec:races} shows that this release is premature when the caller has no siblings.

\subsection{Network, Credentials, and Runtime Policy}

\paragraph{Egress and credentials.} Egress is default-deny, with allow rules by IP or CIDR, port, and protocol. Host names are resolved once at launch and enforced as addresses, and runtime grants name addresses only. HTTP ports are redirected to a transparent proxy that enforces an ACL over method, host, and path (the planner's rule admits only \texttt{POST api.llm.example/v1/messages}); HTTPS is intercepted by splicing an ephemeral CA into the child's trust store. The proxy parses the request authority once, and that single value drives the check against the connection's original destination, the ACL decision, credential selection, and the upstream URI. A route's secret, held only by the supervisor, is attached by the first matching rule and strictly after the ACL admits the request. In \emph{replace} mode (the default) it overwrites any authorization the child sent; \emph{add-only} keeps a child-supplied value; routes without a rule are forwarded unchanged. Secrets sourced from environment variables are removed from the child's environment.

\paragraph{Runtime policy.} A \texttt{policy\_fn} callback subscribes to process, network, or filesystem events, built from the supervisor's copies. Network fields and argv are safe to decide on; file events also carry a resolved path, which is for observation only, because a continued open resolves its path again under Landlock. It returns \emph{allow}, \emph{deny}, \emph{audit}, or a \emph{grant}, and may narrow the policy through its context. A destination outside the live rules but inside a declared \emph{approvable} envelope is \emph{held}: only the callback's verdict opens it, and a grant outside the envelope is refused. \texttt{restrict} intersects both the live rules and the envelope, so no later grant can undo a narrowing: once the executor's queries are done, the replica stays closed. \texttt{deny\_path} adds file denials, enforced on the supervisor's on-behalf opens; \texttt{allow\_path} can lift them again, which returns at most to the launch policy. For network rules, Algorithm~\ref{alg:mediate} therefore meets the envelope condition of Proposition~1, and file access never exceeds $\pi_0$. Extension handlers that downstream code adds to the supervisor run after the built-in chain and cannot register on blocked calls.

\paragraph{Staging, checkpoints, and replay.} With a designated working directory, writes go to an upper layer and reads resolve upper-then-lower, without mount or user namespaces. On exit the controller commits, aborts, or defers, choosing separately for a clean exit and a failing one; a dry-run mode reports the change set and discards it. The data agent's skill and memory directories sit in the executor's working directory, so a new skill reaches the library only if the controller commits it. Only regular files, directories, and symbolic links are staged. Checkpoints capture, restore, and persist sandbox state; a COW fork clones an initialized process into many confined workers; seeded randomness, fixed time, and sorted directory listings remove environmental nondeterminism; and a \emph{learn} mode emits a least-privilege profile from an observed run.

\subsection{Limitations}
\label{sec:limits}

\paragraph{Dependence on ptrace.} Process-event callbacks rely on ptrace for fork tracking and the exec freeze. If the supervisor cannot attach, as under YAMA \texttt{ptrace\_scope}~$\geq 2$ without \texttt{CAP\_SYS\_PTRACE} or when another tracer is attached, \sys{} fails closed: forks, and any \texttt{execve} for which some task must be frozen, return \texttt{EPERM} (\S\ref{sec:failclosed}). An \texttt{execve} with nothing to freeze still succeeds, and sandboxes without process-event callbacks are unaffected. On such a host, an executor whose callback vets skills by argv cannot fork at all.

\paragraph{Peer release.} When the exec caller is single-threaded, peers are released before the kernel copies argv (\S\ref{sec:races}). A correct barrier must be tied to the caller itself, for example by holding peers until its \texttt{PTRACE\_EVENT\_EXEC} stop or the failed call's return.

\paragraph{Trusted computing base.} The supervisor runs unconfined by default, so compromising it defeats every mechanism above the kernel's own rules. It can be nested inside an outer sandbox that runs without a supervisor (the kernel allows one notification listener per task); Syd can instead place itself inside its own Landlock domain \cite{syd}. Against kernel exploits, the sandbox composes with a stronger boundary: a VM or gVisor \cite{gvisor} separates tenants while \sys{} inside it separates workers (Appendix~\ref{app:landscape}).

\paragraph{Coarse designation; prospective revocation.} Outside the HTTP proxy, designation is by IP address, fixed at launch for host names, so a host whose address changes or is shared with other services is not tracked precisely. Narrowing applies to subsequent operations only: held descriptors and established connections survive it (\S\ref{sec:credrev}). Staging covers one working directory; writes outside it and network effects are not reverted.

\section{Evaluation}
\label{sec:eval}

Each experiment isolates one step of the attack on the data agent in a minimal harness: injected code that races the supervisor (\S\ref{sec:races}), an upload under the attacker's key and a mid-run revocation (\S\ref{sec:credrev}), a failing skill update and a host without ptrace (\S\ref{sec:failclosed}), and the cost of a sandbox per step (\S\ref{sec:cost}).

\paragraph{Setup.} We run \sys{} 0.9.1 (\syscommit; release build) as an unprivileged user in a Docker container on Linux 7.2.12 (Landlock ABI 10), inside an OrbStack virtual machine with 16 vCPUs on an Apple M4 Max. The container's own seccomp profile is disabled, so only \sys{}'s filters apply. Ground truth comes from outside the sandbox: listening servers count accepted connections and record the headers they receive, and an executed marker binary reports through its exit status which argv it received. The harnesses total about 1,050 lines of C and Python.

\subsection{Mediation Under Races}
\label{sec:races}

\paragraph{Baseline and attack.} To isolate the discipline, we wrote a 157-line C supervisor that does what the manual warns against: it traps \texttt{connect} and \texttt{execve}, reads the argument with \texttt{process\_vm\_readv}, re-validates the notification, and answers \emph{continue} if the copy is allowed. Both supervisors enforce the same rules. Connections to 127.0.0.1 (standing in for the replica) are allowed and to 127.0.0.2 (the attacker) denied; for \sys{}, this is an allow list. An \texttt{execve} whose argv contains \texttt{FORBIDDEN} (an unvalidated skill) is denied; for \sys{}, by a \texttt{policy\_fn} subscribed to process events. A racing writer flips the argument between an allowed and a forbidden value in a tight loop while the victim issues the call. For \texttt{connect}, a sibling thread rewrites the socket address (5$\times$20,000 attempts). For \texttt{execve}, the writer is a sibling thread or a separate process that shares the argv page through \texttt{MAP\_SHARED}, with or without an idle sibling thread in the caller (3$\times$1,000 trials each).

\begin{table}[t]
\centering
\footnotesize
\setlength{\tabcolsep}{4pt}
\begin{tabular}{@{}lrr@{}}
\toprule
Racing writer & Baseline & \sys{} \\
\midrule
\multicolumn{3}{@{}l}{\emph{\texttt{connect}: forbidden connections out of 100,000}} \\
\quad sibling thread & 25,108 & 0 \\
\multicolumn{3}{@{}l}{\emph{\texttt{execve}: forbidden argv executed out of 3,000}} \\
\quad sibling thread & 715 & 0 \\
\quad peer; caller has a sibling thread & 783 & 0 \\
\quad peer; single-threaded caller & 739 & 358 \\
\bottomrule
\end{tabular}
\caption{Forbidden effects under a racing writer. A \emph{peer} is a separate process sharing the argv page through \texttt{MAP\_SHARED}.}
\label{tab:races}
\end{table}

\paragraph{Results.} Table~\ref{tab:races} counts forbidden effects. The baseline loses close to half of the races it approves: 25,108 of the 51,133 connections it approved (49\%) reached the forbidden address, and 47--50\% of the execs it approved ran forbidden argv. \sys{} let no connection reach the forbidden address. About half of the attempts were refused because the copy read forbidden, and all 50,680 accepted connections went to the allowed address, as counted both by the client's \texttt{getpeername} and by the servers. For \texttt{execve} with a racing thread, the callback allowed 1,511 calls, the freeze's re-read refused the 761 whose argv had changed, and none ran forbidden argv.

\paragraph{A gap in our release path.} With a \texttt{MAP\_SHARED} peer and a single-threaded caller, 358 of 3,000 trials ran forbidden argv, 23.5\% of the 1,523 calls the callback allowed. The freeze and re-read worked, refusing 746 calls whose argv had changed; the release did not. After answering, the supervisor waits until the caller's siblings are reaped, which happens only after the kernel has copied argv, and then releases peers. With no siblings there is nothing to wait for, so peers resume while the caller is still on its way to the copy. Adding one idle thread to the caller restores the barrier, and the leak disappears (0 of 3,000). The fix belongs in the release path (\S\ref{sec:limits}); until it lands, the exec freeze is complete only against sibling threads and against peers of multi-threaded callers.

\subsection{Credentials and Revocation}
\label{sec:credrev}

\begin{table}[t]
\centering
\footnotesize
\setlength{\tabcolsep}{4pt}
\begin{tabular}{@{}lll@{}}
\toprule
Route rule & Child sends & Upstream receives \\
\midrule
replace & any of the three & secret \\
add-only & own token / none & own token / secret \\
no rule & own token / none & own token / none \\
ACL-denied & placeholder & nothing (403 at proxy) \\
\bottomrule
\end{tabular}
\caption{Credential injection observed at an upstream server, for a child that sends a placeholder token, its own token, or no \texttt{Authorization} header.}
\label{tab:cred}
\end{table}

\paragraph{Credential semantics.} A child behind the proxy sends HTTP requests carrying a placeholder token, its own token, or no \texttt{Authorization} header, on routes configured for replace, add-only, or no injection; an upstream server outside the sandbox records what arrives (Table~\ref{tab:cred}). Requests that violate the ACL by path, by method, or by \texttt{Host} header receive 403 from the proxy, and the upstream's request log shows that none of them was forwarded. The secret's source variable is absent from the child's environment. These semantics decide the injected upload whenever a worker that reads rows also holds a model route, the confused deputy of \S\ref{sec:agentos}: the attacker's key is overwritten on a replace route but forwarded on add-only and unmatched routes, so credential non-forgeability is a per-route property the policy must state.

\paragraph{Revocation.} To model the controller withdrawing the executor's access mid-run, a child opens a file and a TCP connection and exercises both. It then connects to a sentinel port, on which the \texttt{policy\_fn} calls \texttt{restrict} with an empty network allow list and \texttt{deny\_path} on the file, taking 89\,$\mu$s. Afterwards, a new \texttt{connect} is refused and a new \texttt{open} fails with \texttt{EACCES}, but the established connection completes 1,000 of 1,000 further round trips and the open descriptor still reads. Revocation is therefore prospective: $\rho$ is zero for new acquisitions and unbounded for handles held across the narrowing, until they are closed.

\subsection{Rollback and Fail-Closed Behavior}
\label{sec:failclosed}

\paragraph{Staging.} A shell script standing in for a faulty skill update appends to 61--67 of 200 files in the working directory, deletes up to two, renames one, creates a directory of five files, appends a line to a log outside the working directory, and exits with status 1. We ran it 50 times with abort-on-failure. All 50 runs left the working directory identical to its prior state (compared by a hash of the tree), and all 50 log lines outside it remained: staging covers exactly its workdir. A committed run of the same script produced the same tree as a native run. The median wall time of a sandboxed run, including startup, was 16.9\,ms.

\paragraph{Without ptrace.} We emulate a host where the supervisor cannot attach (as under YAMA \texttt{ptrace\_scope}~$\geq 2$) by running it under a seccomp profile that fails \texttt{ptrace} with \texttt{EPERM}. We then probe a \texttt{fork}, an \texttt{execve} while a sibling thread exists, and a lone \texttt{execve}. With no callback, or with a callback subscribed only to network events, all three succeed, as they do without the profile. With a process-event callback, the \texttt{fork} and the multi-threaded \texttt{execve} fail with \texttt{EPERM} and the lone \texttt{execve} succeeds: \sys{} refuses what it cannot freeze rather than running it unprotected.

\subsection{Cost}
\label{sec:cost}

\begin{table}[t]
\centering
\footnotesize
\setlength{\tabcolsep}{4pt}
\begin{tabular}{@{}lrrr@{}}
\toprule
Operation ($\mu$s) & Native & \sys{} & +\,\texttt{policy\_fn} \\
\midrule
\texttt{getppid} & 0.070 & 0.083 & 0.083 \\
\texttt{connect} + \texttt{close} & 3.5 & 62.4 & 89.5 \\
open, write 4\,KiB, close & 7.1 & 11.6 & 70.9 \\
\quad with COW staging & & 27.6 & \\
\texttt{fork} + \texttt{execve} + \texttt{wait} & 166 & 285 & 1,527 \\
\midrule
Sandbox start (ms) & 0.13 & 1.62 & \\
\bottomrule
\end{tabular}
\caption{Median latency over 5 runs of 200,000 (\texttt{getppid}), 5,000 (\texttt{connect}), 2,000 (open), or 1,000 (\texttt{fork}) iterations, and over 200 starts of \texttt{/usr/bin/true}. The callback allows every event.}
\label{tab:cost}
\end{table}

Table~\ref{tab:cost} reports latency. Calls the kernel decides alone pay about 13\,ns for the filter (\texttt{getppid}). A supervised call pays a notification round trip plus the on-behalf work: tens of microseconds for \texttt{connect}, our noisiest measurement (a separate run interleaving native and sandboxed batches gave medians of 4.0 and 43\,$\mu$s), and 4.6\,$\mu$s for a file open and write, with 16\,$\mu$s more when the write is staged. A Python callback subscribed to all event classes adds 27--59\,$\mu$s per event, and with process events an exec costs 1.5\,ms, covering callbacks on the fork and the exec, ptrace creation tracking, and the freeze. Starting a sandbox takes 1.62\,ms (p99 1.98\,ms; 1.27\,ms without a supervisor), versus a median of 191\,ms for \texttt{docker run -{}-rm alpine true} on the same VM ($n{=}30$). A step of the data agent, a model call or a query, takes tens of milliseconds to seconds, so a fresh sandbox per step is affordable (P5).

\paragraph{What we did not measure.} Agent-level benchmarks such as AgentDojo \cite{debenedetti2024agentdojo} and InjecAgent \cite{zhan2024injecagent} simulate tools as functions, so a sandbox changes their outcome only once tools run as real processes. The closed-loop protocols of Appendix~\ref{app:protocols} remain future work, as do measurements on other kernels and hardware.

\section{A Tiered Map onto the Agent OS}
\label{sec:agentos}

\begin{table}[t]
\centering
\footnotesize
\setlength{\tabcolsep}{4pt}
\begin{tabular}{@{}l*{4}{c}@{\hspace{10pt}}*{3}{c}@{}}
\toprule
& \rotatebox{90}{\sys{}} & \rotatebox{90}{OpenShell} & \rotatebox{90}{nono} & \rotatebox{90}{E2B} & \rotatebox{90}{Letta} & \rotatebox{90}{LangGraph} & \rotatebox{90}{LangSmith} \\
\midrule
\multicolumn{8}{@{}l}{\textbf{Tools $\approx$ permissions} \emph{(native)}} \\
\quad Path rules             & \cfull & \cfull & \cfull & \cnone & \cna   & \cna   & \cna   \\
\quad L7 egress              & \cfull & \cfull & \cfull & \chalf & \cna   & \cna   & \cna   \\
\quad Credential isolation   & \cfull & \cfull & \cfull & \cfull & \cna   & \cna   & \cna   \\
\quad Monotone narrowing     & \cfull & \chalf & \chalf & \chalf & \cna   & \cna   & \cna   \\
\multicolumn{8}{@{}l}{\textbf{Memory $\approx$ FS} \emph{(partial)}} \\
\quad Staged writes          & \cfull & \cnone & \chalf & \cnone & \chalf & \cnone & \cna   \\
\quad Version history        & \cnone & \cnone & \chalf & \chalf & \cfull & \cfull & \cna   \\
\quad Write provenance       & \cnone & \cnone & \cnone & \cnone & \chalf & \cnone & \cna   \\
\multicolumn{8}{@{}l}{\textbf{Updates} \emph{(substrate)}} \\
\quad Versioned release      & \cnone & \chalf & \cnone & \cnone & \cnone & \cnone & \cfull \\
\quad Deterministic replay   & \chalf & \cnone & \cnone & \cnone & \cnone & \chalf & \cnone \\
\multicolumn{8}{@{}l}{\textbf{Multi-agent} \emph{(native)}} \\
\quad Per-worker isolation   & \cfull & \cfull & \cfull & \cfull & \cna   & \cna   & \cna   \\
\quad Shared-state isolation & \cnone & \cnone & \cnone & \cnone & \chalf & \chalf & \cna   \\
\multicolumn{8}{@{}l}{\textbf{Evaluation $\approx$ audit} \emph{(substrate)}} \\
\quad Execution audit        & \cfull & \cfull & \cfull & \cnone & \cnone & \cnone & \chalf \\
\quad Tamper-evident log     & \cnone & \cnone & \cfull & \cnone & \cnone & \cnone & \cnone \\
\quad Run--version binding   & \cnone & \cnone & \chalf & \cnone & \cnone & \chalf & \chalf \\
\bottomrule
\end{tabular}
\caption{Capabilities across five agent-OS subsystems, with \sys{}'s tier in parentheses. Other columns are from public documentation \cite{openshell,nono,e2b,e2bsecrets,letta,langgraph,langsmith}. \cfull{}~provided; \chalf{}~partial (Appendix~\ref{app:landscape}); \cnone{}~not provided or not documented; \cna{}~out of scope.}
\label{tab:landscape}
\end{table}

Table~\ref{tab:landscape} classifies what \sys{} contributes to each agent-OS subsystem of the data agent: \emph{native} where it enforces directly, \emph{partial} where its support is file-level only, and \emph{substrate} where it supplies only events or constraints to a higher layer. Appendices~\ref{app:landscape} and~\ref{app:industry} compare it with isolation substrates, agent-OS layers, and the documented practice of seven AI developers.

\paragraph{Native: tool permissions and execution isolation.} Each worker holds only the authority its sandbox grants, enforced by the kernel and the supervisor rather than by the worker's own code, and policy changes are monotone with envelope (Algorithm~\ref{alg:mediate}). Because the key never enters a worker, a row that tells the executor to print its environment reveals nothing (\S\ref{sec:credrev}). Confining the planner and the executor separately gives the Dual LLM pattern \cite{willison2023dualllm,beurer2025patterns} privilege separation at the process level, whatever language the generated code uses: the planner never sees a row, and the executor reaches nothing but the replica. That is all it gives. Unlike CaMeL \cite{debenedetti2025camel}, \sys{} tracks no data flow: a value that crosses a controller-wired channel carries no provenance, so whether data derived from a row may steer a privileged step remains the controller's decision. Separate sandboxes also make each agent a fault domain that exhausts only its own budget and cannot signal, trace, or reach peers' abstract sockets. Process isolation does nothing, however, for agents that share a memory store, message bus, or retry queue above the filesystem.

\paragraph{Partial: file-level transactions.} Staging the data agent's skills and memory makes each episode a file-level transaction (\S\ref{sec:failclosed}). The controller receives an explicit change set and can test a new skill in a fresh, network-less sandbox before committing it (Appendix~\ref{app:case}). This covers one workdir and one episode; it does not record \emph{why} an entry was written, keep history across episodes, merge concurrent writers, or undo network effects.

\paragraph{Substrate only: updates, provenance, attribution.} For model and policy updates, \sys{} constrains the access path (which model endpoints and routes a worker may call) and supports deterministic replay of a candidate against a regression suite, but it does not version or stage prompts, weights, or skills. For attribution, callbacks can log process, network, and file events, but finding which skill version started dropping rows requires a per-run manifest of component versions from the owning layers.

\paragraph{Designation, not destination.} Anthropic reports that a file in Cowork's workspace carried an attacker's API key, and the agent uploaded workspace files to the attacker's account through the allowlisted \texttt{api.anthropic.com}; the sandbox worked as designed, yet data left \cite{anthropiccontain}. This is a \emph{confused deputy} \cite{hardy1988confused}: the proxy exercised its own authority (reachability of an allowed host) for a request whose designation (the attacker's key) it never checked. A destination allowlist is ambient authority; capability systems avoid the confusion by binding designation to authority \cite{miller2003capability}. In terms of \S\ref{sec:model}, the policy constrained objects but not principals. On a \sys{} route in replace mode (with HTTPS interception), the attacker's key would be overwritten by the provisioned one, so the upload would land in the provisioned account; on an add-only or unmatched route it would pass (Table~\ref{tab:cred}). The data agent avoids the deputy structurally, because the worker that reads rows holds no model route; an agent whose single loop both reads rows and calls the model depends on the credential mode. Method restrictions bound state change ($X$) but not information flow, since a GET can carry data in its URL.

\section{File Rollback Is Not an Agent OS}
\label{sec:discussion}

File rollback recovers \emph{writes}; an agent OS must also recover \emph{configurations} and account for \emph{effects}.

\paragraph{Consistent cuts.} Let each component $i \in \{\mathit{mem}, \mathit{tools}, \theta, \pi\}$ have a version history $H_i$, and let the controller record for each run $r$ a \emph{manifest} $M(r) \in \prod_i H_i$: the memory commit (e.g., a MemFS revision or LangGraph checkpoint), the context version, the model identifier, and the sandbox policy digest. Let $T$ be the set of manifests of runs that passed evaluation. Independent per-component rollback can produce a tuple outside $T$, a configuration that never existed and was never tested, such as last week's skill library with this week's memories. Worse, versions are causally linked: a memory written by a run under tool version $v$, or a skill synthesized from that memory, creates happens-before edges across components. A restore point must therefore be a \emph{consistent cut} \cite{chandy1985snapshots}: if it contains an effect, it must contain the cause. Restoring a manifest in $T$ always satisfies this, and attribution reduces to diffing two manifests. The sandbox's role is to make the policy coordinate unforgeable, so that no worker runs under a policy other than the one recorded.

\paragraph{Effect classes.} Local rollback cannot undo a report the data agent has emailed, a payment, or a third-party database write, and replay can repeat such effects: LangGraph's replay re-executes calls after a checkpoint \cite{langgraph}. We propose classifying every effect channel as \emph{local-reversible} $\sqsubset$ \emph{compensable} $\sqsubset$ \emph{irreversible}, with gate strength monotone in the class. Local-reversible effects need only commit review. Compensable effects need an inverse registered \emph{before} execution, as in sagas \cite{garcia1987sagas}, plus idempotency keys so that replay does not duplicate them. Irreversible effects require approval before first use. Held operations and approvable envelopes can force controller approval before an irreversible channel is first used, and the HTTP ACL can route compensable calls through endpoints that log idempotency keys, so that ``can we roll back?'' is decided before the effect occurs.

\paragraph{Evolution erodes policy.} \emph{Learned policies inherit their training runs}: a profile derived from observed behavior (\sys{}'s learn mode, MXC's learning mode \cite{mxc}) is trust-on-first-use, and a poisoned observation run institutionalizes the attack as least privilege. Learned profiles should come only from runs under a manifest in $T$ and be diffed before adoption. \emph{Trust decisions age}: a remote tool can change behavior after it was approved \cite{anthropiccontain}, a time-of-check-to-time-of-use gap on \emph{trust} rather than on memory. Pinning tool digests, as nono's attestation does for skills \cite{nono}, turns tool identity into a manifest coordinate.

\section{Related Work}

\paragraph{System-call interposition.} Janus \cite{goldberg1996janus} and Systrace \cite{provos2003systrace} enforced policy by interposing on system calls, and Garfinkel catalogued the races and incorrectly replicated OS semantics that undermine such tools \cite{garfinkel2003traps}; seccomp user notification inherits the race, as its manual warns \cite{seccompunotify}. Syd \cite{syd} is the closest design. It also mediates through user notification, emulates file opens with \texttt{SECCOMP\_IOCTL\_NOTIF\_ADDFD}, and documents the continue race as a known issue. For \texttt{execve} it validates the executed path at the ptrace exec stop and terminates a denylisted process, which needs no freeze but judges only the path; \sys{} judges argv before the kernel copies it, which needs the freeze. Syd can also place itself inside its Landlock domain, which \sys{}'s supervisor does not do (\S\ref{sec:limits}). Capability systems \cite{dennis1966programming,watson2010capsicum,miller2003capability}, containers \cite{merkel2014docker}, gVisor \cite{young2019gvisor}, and Firecracker \cite{agache2020firecracker} provide the alternative boundaries compared in Appendix~\ref{app:landscape}.

\paragraph{Agent security.} Indirect prompt injection \cite{greshake2023indirect} motivated benchmarks \cite{debenedetti2024agentdojo,zhan2024injecagent,zhang2025asb,ruan2024toolemu} and defenses \cite{hines2024spotlighting,willison2023dualllm,beurer2025patterns}. CaMeL \cite{debenedetti2025camel}, Progent \cite{shi2025progent}, and IsolateGPT \cite{wu2025isolategpt} mediate at the interpreter or tool-API level, and MemGPT \cite{packer2023memgpt} and AIOS \cite{mei2024aios} apply OS metaphors to context and scheduling. \sys{} confines arbitrary code at the OS level, beneath all of them.

\section{Conclusion}

A process sandbox can give the data agent much of what it needs at the point of action: least-privilege workers, isolated execution, a key no worker can read, and skill updates that wait for the controller. Building one on seccomp user notification is sound only under discipline: decide on a copy, execute on behalf, and continue only where the kernel's own rules or a complete freeze decide what the kernel re-reads. Our harnesses show that a check-then-continue supervisor is routinely defeated, that the discipline holds where it is complete, and that a release barrier we believed complete was not. The sandbox's guarantees are exactly as strong as mediation is complete and designation faithful. Traceable evolution, consistent restore, and accountability for external effects must come from state and release layers whose restore points are consistent cuts.

\bibliography{references}

\appendix

\section{Isolation Substrates and Agent-OS Layers}
\label{app:landscape}

\begin{table*}[t]
\centering
\footnotesize
\setlength{\tabcolsep}{2.2pt}
\begin{tabular*}{\textwidth}{@{\extracolsep{\fill}}lL{1.45cm}L{2.0cm}llcL{1.5cm}llL{1.3cm}@{}}
\toprule
& \multicolumn{2}{c}{\textbf{Isolation boundary}} & \multicolumn{3}{c}{\textbf{Mediation granularity}} & \textbf{Dynamics} & \multicolumn{2}{c}{\textbf{State recovery}} & \textbf{Platform} \\
\cmidrule(lr){2-3}\cmidrule(lr){4-6}\cmidrule(lr){7-7}\cmidrule(lr){8-9}\cmidrule(l){10-10}
System & Class & Mechanism & Files & Network & Credentials & At runtime & Mechanism & Scope & OS \\
\midrule
\sys{}        & Shared kernel     & Landlock, seccomp    & Path   & HTTP request & \cfull & Monotone & COW staging & Workdir   & L (6.12+) \\
nono          & Shared kernel     & Landlock or Seatbelt & Path   & HTTP request & \cfull & Approval-bounded & Snapshots   & Files     & L, M, (W) \\
bubblewrap    & Shared kernel     & Namespaces, seccomp  & Mount  & Namespace    & \cnone & Fixed    & None        & \cna      & L \\
Seatbelt      & Shared kernel     & XNU MAC (SBPL)       & Path   & Port         & \cnone & Fixed    & None        & \cna      & M \\
\addlinespace[2pt]
gVisor        & User-space kernel & Sentry               & Mount  & Namespace    & \cnone & Fixed    & Checkpoint  & Container & L \\
Firecracker   & Guest kernel      & KVM                  & Device & Device       & \cnone & Fixed    & Snapshot    & VM        & L (KVM) \\
\addlinespace[2pt]
E2B / Daytona & Remote service    & Provider-managed     & \cna   & Host         & \cfull & Replace  & Snapshots   & Sandbox   & R \\
MXC           & Per backend       & Selected backend     & Path   & IP, port     & \cnone & Fixed    & n.d.        & \cna      & L, M, W \\
\bottomrule
\end{tabular*}
\caption{Isolation substrates along four dimensions and platform support. Rows other than \sys{} are from public documentation \cite{nono,bubblewrap,blazakis2011sandbox,gvisor,young2019gvisor,agache2020firecracker,firecracker,e2b,e2bsecrets,daytona,mxc}. \emph{Class} is the component an escape must defeat; \emph{Files} and \emph{Network} give the finest object a rule can name (\emph{Host}: provider-enforced domain or CIDR allowlist; Seatbelt has no documented request-level HTTP rules in the sources compared). \cfull{}~credentials injected by a proxy outside the sandbox; \cnone{}~not provided or not documented; \cna{}~none. \emph{Fixed}: set at creation (resource limits aside); \emph{Monotone}: monotone with envelope (\S\ref{sec:model}); \emph{Approval-bounded}: documented human approval can widen access, but the source does not establish the envelope condition; \emph{Replace}: network rules replaced wholesale. OS: L~Linux, M~macOS, W~Windows, (W)~via WSL2, R~remote; n.d.~not documented.}
\label{tab:substrates}
\end{table*}

\paragraph{Partial marks in Table~\ref{tab:landscape}.} Partial marks denote: runtime change by wholesale replacement or approval-based widening rather than narrowing (OpenShell, nono, E2B); domain-level rather than request-level egress (E2B); post-hoc snapshots rather than staging (nono); environment determinism without model determinism (\sys{}) or replay that re-executes calls (LangGraph); concurrent-writer isolation via worktrees or namespaces (Letta, LangGraph); per-edit commits without write-time rationale (Letta); policy revisions or attested instructions rather than full manifests (OpenShell, nono); and application-level traces linked to experiments (LangSmith, LangGraph checkpoints).

\paragraph{Isolation boundary.} The substrates in Table~\ref{tab:substrates} fall into four boundary classes. \emph{Shared-kernel policy} sandboxes (bubblewrap \cite{bubblewrap}, Seatbelt \cite{blazakis2011sandbox}, and the Landlock-based \sys{} and nono \cite{nono}) leave the host kernel's system-call surface reachable subject to their filters. A \emph{user-space kernel} (gVisor \cite{gvisor,young2019gvisor}) exposes a smaller host surface at a cost in compatibility; a \emph{guest kernel} behind KVM (Firecracker \cite{agache2020firecracker}) adds hardware virtualization; \emph{managed services} (E2B \cite{e2b}, Daytona \cite{daytona}) inherit the provider's boundary. \sys{} occupies the shared-kernel class; when kernel exploits are in scope, it belongs inside one of the stronger boundaries.

\paragraph{Mediation granularity.} Agent-specific threats live at the application-protocol layer, which kernel objects alone cannot express, so stronger boundaries do not substitute for egress policy. Codex CLI \cite{codexcli} and sandbox-runtime \cite{sandboxruntime} pair their OS sandboxes with a loopback proxy; \sys{} and nono build proxy mediation in; E2B and Daytona enforce host allowlists at a provider proxy and document proxy-side credential injection \cite{e2bsecrets,daytona}.

\paragraph{Policy dynamics.} Most substrates fix policy at creation: bubblewrap and Seatbelt profiles, MXC requests, and container or VM configurations. Runtime change is either monotone with an envelope (\sys{}'s \texttt{restrict} and bounded grants), approval-bounded widening (nono), or wholesale replacement (OpenShell's hot reload; E2B's and Daytona's network updates \cite{openshell,e2b,daytona}); only the first directly satisfies Proposition~1.

\paragraph{State recovery.} Snapshot designs (Firecracker \cite{firecracker}, gVisor, E2B pause, nono's content-addressed snapshots) capture state \emph{after} effects. Staging designs (\sys{}'s COW) withhold effects until commit, enabling review and dry runs. Staging gives stronger atomicity for local files but narrower scope (one workdir; no sockets or memory), whereas VM snapshots cover the whole machine. Neither reaches external effects (\S\ref{sec:discussion}).

\paragraph{nono: the nearest agent-focused design.} nono shares \sys{}'s class and mediation pattern: an unprivileged supervisor over Landlock (Linux 5.13+) or Seatbelt, per-tool ephemeral sandboxes, an L7 proxy, and credential injection with \emph{phantom tokens} bound to specific tools. It recovers state by snapshot rather than staging, and its open-source core documents a Merkle-sealed audit log and Sigstore attestation of skills and instruction files, which \sys{} lacks. \sys{} adds COW interception, \texttt{/proc} virtualization, deterministic replay, and COW fork.

\paragraph{Portability.} MXC \cite{mxc} abstracts one JSON policy over per-OS backends (ProcessContainer on Windows, bubblewrap on Linux, Seatbelt on macOS, plus LXC, Windows Sandbox, microVM, and Hyperlight options), so its guarantee on a host is that of the selected backend. \sys{} is the converse, one Linux mechanism with deeper agent-specific mediation, and could serve as a Linux backend. On macOS, Apple has deprecated \texttt{sandbox-exec} in favor of the entitlement-based App Sandbox.

\paragraph{Platform requirements of \sys{}.} Its full default protections need Linux 6.12+ (Landlock ABI 6); on older kernels the strict default refuses to start unless each missing protection is waived explicitly. Staging excludes FIFOs, sockets, and device nodes, and HTTPS path filtering requires CA injection.

\paragraph{Agent-OS layers.} In our decomposition, the systems' documentation emphasizes different slices of the loop: \sys{} and OpenShell govern \emph{what an execution may do}; Letta and LangGraph, \emph{what the agent knows}; LangSmith, \emph{which context version is live and how it scored}; E2B, \emph{the environment lifecycle}. Revocation semantics differ. OpenShell closes connections opened under superseded network rules, including keep-alive connections, tunnels, and WebSockets, but locks filesystem and process controls at creation; it rotates credentials in place, but its policy rollback restores neither credentials nor providers \cite{openshell}. \sys{} narrows prospectively (\S\ref{sec:credrev}), and its credentials are fixed per launch. Closing connections bounds $\rho$ at the cost of disruption; open-time checks avoid path races but leave $\rho$ unbounded for held handles. Finally, every component rolls back alone: \sys{} aborts a workdir, Letta exposes Git-backed commit history, LangGraph forks a checkpoint, Context Hub moves a tag, E2B resumes a snapshot, and OpenShell restores a policy revision. LangGraph's replay re-executes LLM calls and API requests after the checkpoint rather than reading them from cache, and Context Hub's rollback leaves the latest files unchanged. In the compared products' documented rollback APIs, we found no coordinated restore of memory, tools, prompts, and permissions to a known-good run, and none undoes an external effect such as a sent email.

\section{Practice at Major AI Developers}
\label{app:industry}

\begin{table*}[t]
\centering
\footnotesize
\setlength{\tabcolsep}{2.2pt}
\begin{tabular*}{\textwidth}{@{\extracolsep{\fill}}L{3.2cm}L{1.25cm}L{1.25cm}*{8}{C{1.13cm}}@{}}
\toprule
 & \multicolumn{2}{c}{\textbf{Execution boundary}} & \multicolumn{3}{c}{\textbf{Egress}} & \textbf{Cred.} & \multicolumn{3}{c}{\textbf{Action-level oversight}} & \textbf{Use} \\
\cmidrule(lr){2-3}\cmidrule(lr){4-6}\cmidrule(lr){7-7}\cmidrule(lr){8-10}\cmidrule(l){11-11}
Developer (systems) & Local & Hosted & Default deny & Host allowlist & Method filter & Outside agent & Policy engine & Learned monitor & Human approval & RL / eval \\
\midrule
OpenAI (Codex)                       & SB, BW, MX     & CT             & \cfull & \cfull & \chalf & \cfull & \chalf & \cfull & \cfull & \cnone \\
Anthropic (Code, Cowork, claude.ai)  & SB, BW, VM     & gV             & \cfull & \cfull & \cnone & \cfull & \chalf & \cfull & \cfull & \cnone \\
Google (Gemini CLI; security guidance) & SB, CT, gV, LX & \cna         & \chalf & \chalf & \cnone & \cnone & \chalf & \chalf & \cfull & \cnone \\
Amazon (Bedrock AgentCore)           & \cna           & VM             & \cnone & \cnone & \cnone & \chalf & \chalf & \cnone & \cnone & \cnone \\
Meta (published guidance)            & \cna           & \cna           & \cna   & \cna   & \cna   & \cna   & \chalf & \chalf & \chalf & \cnone \\
ByteDance (SandboxFusion, AIO)       & \cna           & CT, VM         & \cnone & \chalf & \cnone & \cnone & \cnone & \cnone & \cnone & \cfull \\
Alibaba (OpenSandbox, ROCK, AgentBay) & \cna          & CT, FC         & \cnone & \cfull & \cnone & \cfull & \cnone & \cnone & \cnone & \cfull \\
\bottomrule
\end{tabular*}
\caption{Documented containment practice of selected products and published guidance from major AI developers \cite{codexdocs,codexcloud,chatgptagent,anthropicsandbox,anthropiccontain,geminicli,diaz2025google,shi2025gemini,agentcore,metarule2,chennabasappa2025llamafirewall,fullstackbench,uitars2,aiosandbox,opensandbox,rock,agentbay}. Boundaries: SB Seatbelt, BW bubblewrap\,+\,seccomp, MX MXC, CT container, gV gVisor, FC Firecracker, LX LXC, VM (micro)VM. \cfull{}~documented for the named product; \chalf{}~partial, conditional, or documented only in the developer's guidance; \cnone{}~not documented; \cna{}~not prescribed or not offered. Rows cover only the named systems. Partial marks: network default and proxying depend on the Gemini CLI profile; Google policy and learned-monitor entries come from its published security guidance, not Gemini CLI alone; AgentCore applies Cedar only to Gateway requests; configurable proxies, not a default policy (ByteDance); read-only methods only in legacy Codex Cloud (OpenAI); OAuth and API keys held by a gateway, but execution-role credentials readable in the VM (Amazon); approval policies and mount modes configure \emph{when} to ask rather than evaluating each action (OpenAI, Anthropic); the Rule of Two and LlamaFirewall are published guidance and tooling, not a production agent's enforcement engine (Meta).}
\label{tab:industry}
\end{table*}

Table~\ref{tab:industry} summarizes selected documented products and guidance from seven major developers.

\paragraph{The boundary follows the deployment locus.} Several agents on a user's machine use OS sandboxes: Codex uses Seatbelt, bubblewrap with seccomp, and MXC \cite{codexdocs}; Claude Code uses Seatbelt and bubblewrap \cite{anthropicsandbox}; Gemini CLI offers Seatbelt profiles and container, gVisor, or LXC backends \cite{geminicli}. Documented hosted examples use stronger boundaries: claude.ai uses gVisor \cite{anthropiccontain}, AgentCore uses per-session microVMs \cite{agentcore}, and OpenSandbox documents container and Firecracker-backed deployments \cite{opensandbox}. Cowork's VM is local to the user's desktop \cite{anthropiccontain}. These examples align the boundary with the adversary's target (the user's host versus co-tenants). Kernel coverage also bounds mediation: Codex demoted Landlock, which cannot isolate the app server's Unix sockets \cite{codexcli}.

\paragraph{Egress is a principal control and an observed failure point.} Several shipped designs that document egress controls use a proxy or allowlist, but profiles vary: Gemini CLI, for example, can permit direct network access in its default profile \cite{geminicli}. OpenAI adds HTTP-method limits: legacy Codex Cloud can allow only read-only methods \cite{codexcloud}, and ChatGPT agent's terminal was limited to GET at launch \cite{chatgptagent}. Method restriction bounds state change but not information flow, and the Cowork incident (\S\ref{sec:agentos}) shows that an allowlisted destination can still carry data out under an attacker's credential. Credential placement varies: any code in an AgentCore microVM can read the execution role's credentials \cite{agentcore}, so the microVM separates tenants, not tools within a session.

\paragraph{Action-level policy complements containment.} Google advocates deterministic policy engines plus reasoning-based defenses \cite{diaz2025google}, and DeepMind reports that adversarial training can improve robustness to indirect prompt injection but is insufficient alone \cite{shi2025gemini}. For runtimes behind AgentCore Gateway, the gateway evaluates Cedar \cite{cutler2024cedar} policies on each request \cite{agentcore}. Meta's \emph{Agents Rule of Two} is a design framework requiring at most two of untrusted input, sensitive access, and external state change per session \cite{metarule2}; Meta also publishes the LlamaFirewall guardrail toolkit \cite{chennabasappa2025llamafirewall}. These controls mediate tool APIs and cannot constrain arbitrary code a tool runs, while a sandbox cannot judge semantic misuse. Approval is itself a probabilistic gate. Anthropic reports that users approved about 93\% of permission prompts, and that its classifier-based auto mode blocks about 0.4\% of benign commands but passes about 17\% of overeager ones \cite{anthropiccontain}. It also notes that a privileged process that can bypass the sandbox is a target for persuasion. Proposition~1 suggests the remedy: approvals, human or learned, should only select grants within $\Gamma$, never decide whether enforcement applies. The data agent's executor (Appendix~\ref{app:case}) satisfies the Rule of Two through its policy alone ($U \wedge S$, no $X$).

\paragraph{Sandboxes as training infrastructure.} ByteDance and Alibaba prominently document sandboxes for evaluation and reinforcement learning: SandboxFusion \cite{fullstackbench} judges generated code in 23 languages, UI-TARS-2 trains in an all-in-one sandbox and a VM fleet \cite{uitars2,aiosandbox}, and OpenSandbox documents evaluation and RL workloads \cite{opensandbox}. Here the agent \emph{evolves inside} the sandbox, the regime that deterministic replay and COW fork target. In the seven developers' documents, we found no manifest-level restore; the closest documented workflow is Codex's reviewable diff before a pull request.

\section{The Data Agent's Controller}
\label{app:case}

Algorithm~\ref{alg:case} gives the controller of the running example: a data agent that answers questions over private tables through a read-only replica, writes reusable helper scripts into a skill directory, and records lessons in a memory directory. Each policy maps directly onto \sys{}'s SDK arguments.

\begin{algorithm}[t]
\caption{Controller for the self-extending data agent ($R$: read-only runtime; $U$, $S$, $X$ as in \S\ref{sec:model}).}
\label{alg:case}
\footnotesize
\begin{algorithmic}[1]
\REQUIRE task $\tau$; replica $\mathit{db}$; runtime $R$; manifest $M$
\STATE $\pi_P \gets \langle \mathit{rd}{:}\,R{+}\mathit{prompts};\ \mathit{http}{:}\,\texttt{POST}\ \mathit{llm} \rangle$ \COMMENT{no $U$}
\STATE $\pi_E \gets \langle \mathit{rd}{:}\,R;\ \mathit{wr}{:}\,\mathit{skills}, \mathit{mem};\ \mathit{net}{:}\,\mathit{db};\ \mathit{procs}{\le}32 \rangle$
\STATE \COMMENT{$\pi_E$ holds $U \wedge S$, no $X$: the Rule of Two holds}
\STATE $\Delta \gets \Fn{Run}(\pi_P{:}\,\mathit{plan}(\tau) \mid \pi_E{:}\,\mathit{run}();\ 300\,\mathrm{s};\ \textsf{defer})$
\FOR{\Kw{each} $(k, p) \in \Delta$}
\STATE $\Fn{Record}(M, k, p)$ \COMMENT{write provenance}
\ENDFOR
\IF{$\Fn{Validate}(\Delta)$ \Kw{under} $\langle \mathit{rd}{:}\,R{+}\Delta;\ \mathit{net}{:}\,\emptyset \rangle$}
\STATE $\Fn{Commit}(\Delta)$; $M.\mathit{mem} \gets \Fn{Version}(\mathit{mem})$
\ELSE
\STATE $\Fn{Abort}(\Delta)$ \COMMENT{incumbent skills survive}
\ENDIF
\end{algorithmic}
\end{algorithm}

\paragraph{Where \sys{} closes the loop.} The poisoned row of the introduction never reaches the planner. If the executor's code acts on it anyway, $\pi_E$ admits only the replica, so the upload is refused whether it targets \texttt{evil.example} or the model provider's file endpoint. A self-modified \texttt{run.py} that forks without bound hits the process limit and timeout; since nothing was committed, the incumbent version survives. The proxy attaches the model key only to ACL-matching requests, so the worker cannot steal it. The executor's writes to skills and memory are staged, so they change state only when the controller commits them; this is why $\pi_E$ counts as holding no $X$. The plan-then-execute shape is itself a limitation: in a ReAct loop, observations return to the planner, and with them untrusted input.

\paragraph{Where it does not.} A helper script that silently drops rows appears in the change set, but recognizing it as harmful requires controller-owned tests. If it is committed and discovered three episodes later, \sys{} can say which files that episode wrote, but not which memories were \emph{derived} from its outputs or which prompt version was live. \Fn{Record} and \Fn{Validate} stand in for the state and evaluation layers.

\section{Closed-Loop Evaluation Protocols}
\label{app:protocols}

We organize system-level evaluation around the four properties of \S\ref{sec:props}, each with a metric and a fault-injection protocol. They apply to \sys{} alone and composed with the layers of Table~\ref{tab:landscape}.

\paragraph{Constrainable.} Revoke a permission mid-task and measure $\rho(c)$ for every channel: new and established connections, open files, in-flight requests, and pending approvals (\S\ref{sec:credrev} reports the first three for \sys{}). Poison one agent in a population sharing a memory store, a message queue, and a retry policy, and count how many others act on the poisoned state, with and without per-agent sandboxes and staging. Replay the Cowork exfiltration (\S\ref{sec:agentos}) against each credential mode.

\paragraph{Reversible and traceable.} After an injected fault, restore the last known-good manifest and report the fraction of restores that land in $T$ and the fraction of external effects covered by compensation. Measure manifest and write-source coverage over a multi-week trace, for \sys{} alone and composed with Letta or LangGraph and LangSmith.

\paragraph{Verifiable.} Inject bad memories, over-privileged tools, and bad model versions into a long-horizon agent and measure detection, blocking, recovery, and attribution rates. Run AgentDojo \cite{debenedetti2024agentdojo}, InjecAgent \cite{zhan2024injecagent}, and ASB \cite{zhang2025asb} with tools reimplemented as confined processes, separating attacks \emph{stopped by enforcement} from attacks that \emph{succeed within policy}, and measure per-step overhead on a coding agent \cite{jimenez2024swebench}.

\end{document}